\documentclass{WileyMSP-template}
\usepackage{siunitx}
\usepackage{mhchem}
\usepackage{csquotes}
\usepackage{xcolor}
\usepackage[normalem]{ulem}

\newcommand{\rev}[1]{#1}                  

\begin{document}

\pagestyle{plain}

\title{Probing Site‑Dependent Hybridization in h‑BN/Pt(110): \\
Nanoscale Interplay between Corrugation, Electronic States, and Work Function}

\maketitle


\author{Marco Thaler*}
\author{Florian Mittendorfer}
\author{Erminald Bertel}
\author{Laerte L. Patera*}


\dedication{}

\begin{affiliations}
Dr. M. Thaler, Prof. Dr. E. Bertel, Prof. Dr. L. L. Patera\\
Department of Physical Chemistry, University of Innsbruck, 6020 Innsbruck, Austria\\
Email Address: marco.thaler@uibk.ac.at, laerte.patera@uibk.ac.at

Dr. F. Mittendorfer\\
Institute of Applied Physics, TU Wien, 1040 Vienna, Austria 

\end{affiliations}



\begin{abstract}

Strongly interacting hexagonal boron nitride (h‑BN)/metal interfaces are characterized by hybridization between metal d-states and \ce{N} $\mathrm{p_z}$ orbitals, often modulated by moiré-induced corrugation, rendering the interaction site dependent. To date, this hybridization has been predicted by density functional theory (DFT) and probed experimentally only through spatially averaging techniques, which lack the lateral resolution to resolve differences across distinct moiré regions. Here, the site‑dependent interaction between monolayer h‑BN and Pt(110) is investigated by combining scanning probe microscopy (SPM) and density functional theory (DFT). The h-BN/Pt(110) interface forms a moiré superstructure with pronounced corrugation, causing a modulation of the Pt electronic states across the moiré, consistent with an adsorbate‑induced modification of the surface barrier. An antibonding Pt $\mathrm{d}$–\ce{N} $\mathrm{p_z}$ hybrid state is resolved near the Fermi level ($E_\mathrm{F}$) and is pushed above $E_\mathrm{F}$ at strongly coupled sites, indicating partial charge transfer and local bond formation. Field‑emission resonance spectroscopy reveals a spatially modulated work function for the h‑BN-covered Pt(110) surface. These results provide the first site‑resolved experimental observation of \ce{N} $\mathrm{p_z}$-metal $\mathrm{d}$ hybridization in an h‑BN/metal interface and identifies a microscopic approach for engineering charge transfer and work function landscapes in 2D adlayer/metal systems.

\end{abstract}


\section{Introduction}

Ever since the successful isolation of graphene~\cite{novoselovElectricFieldEffect2004}, two-dimensional materials have gained significant attention due to their unique properties and potential applications. Among these materials, monolayers of hexagonal boron nitride (h‑BN) stand out due to their exceptional chemical and thermal stability~\cite{liStrongOxidationResistance2014}, high mechanical strength~\cite{falinMechanicalPropertiesAtomically2017} and thermal conductivity~\cite{caiHighThermalConductivity2019}. Unlike semimetallic graphene, h-BN exhibits a band gap of $\approx\SI{6}{\electronvolt}$~\cite{zungerOpticalPropertiesHexagonal1976, kubotaDeepUltravioletLightemitting2007}, rendering it an excellent decoupling layer for graphene-based electronic devices~\cite{shenTwodimensionalmaterialsbasedTransistorsUsing2024, yankowitzGrapheneHexagonalBoron2014, fukamachiLargeareaSynthesisTransfer2023, deanBoronNitrideSubstrates2010, kimSynthesisCharacterizationHexagonal2012}. In addition, defects in h-BN have been reported to act as single-photon emitters with excellent spectral properties~\cite{moonHexagonalBoronNitride2023, tranQuantumEmissionHexagonal2016, tranRobustMulticolorSingle2016, qiuAtomicElectronicStructure2024}, which are a key ingredient for quantum information technology. Corrugated and highly regular h-BN layers grown on crystalline metal surfaces can serve as templates for metal cluster deposition to tailor their geometric and electronic configuration~\cite{ovariHexagonalBoronNitride2024, kerschbaumerCopperClustersHBNcovered2022, willMonolayerHexagonalBoron2018, hartlSiliconClusterArrays2022}. Furthermore, h-BN has been exploited to electronically decouple organic molecules~\cite{zhangUllmannlikeCovalentBond2023, chesnyakStripelikeHBNMonolayer2024, haoSelectiveFormationHomochiral2024} and even covalent organic frameworks~\cite{rizzoRevealingLocalElectronic2020} from metal substrates. 

Research on h-BN/metal interfaces has largely centered on three-fold symmetric fcc(111) and hcp(0001) substrates~\cite{auwarterHexagonalBoronNitride2019}, although lower‑symmetry facets have increasingly come into focus~\cite{auwarterHexagonalBoronNitride2019,steinerQuasiliquidLayerPromotes2019,michelyGrowthAlignedTwisted2024, chesnyakStripelikeHBNMonolayer2024}. Across all h-BN/metal systems an overall reduction of the work function $\Phi_\mathrm{avg}$ is observed upon h-BN formation and is commonly attributed to the so-called \enquote{push-back} effect~\cite{auwarterHexagonalBoronNitride2019}. Briefly, the adlayer reduces the intrinsic surface dipole of the metal by suppressing electron spill‑out at the surface via Pauli repulsion, thus lowering $\Phi_\mathrm{avg}$. In strongly interacting systems, hybridization-induced interfacial charge transfer further contributes to the interface dipole and typically reinforces the decrease in $\Phi_\mathrm{avg}$. In general, a shorter adsorption height corresponds to a greater reduction in $\Phi_\mathrm{avg}$~\cite{bokdamSchottkyBarriersHexagonal2014}. For example, in a weakly interacting system like h-BN/Cu(111) a comparably large adsorption height of $d_{\mathrm{h-BN/M}}\approx\SI{0.33}{\nano\meter}$~\cite{schwarzCorrugationWeaklyInteracting2017, brulkeLongVerticalDistance2017} corresponds to a modest reduction of the work function $\Delta\Phi_\mathrm{avg}=\SI{-0.24}{\electronvolt}$~\cite{preobrajenskiMonolayerHBNChemisorbed2005}. In contrast, in strongly interacting systems such as h-BN/Ni(111) with a smaller adsorption height of $d_{\mathrm{h-BN/M}}=\SI{0.211}{\nano\meter}$~\cite{muntwilerSurfaceSciencePEARL2017}, significantly larger work function reductions of $\Delta\Phi_\mathrm{avg}=\SI{-1.61}{\electronvolt}$ have been reported~\cite{preobrajenskiMonolayerHBNChemisorbed2005}.

The formation of atomically flat films~\cite{muntwilerSurfaceSciencePEARL2017} of h-BN on metals has been reported as well as corrugated moiré superstructures with corrugations as large as $\approx\SI{0.19}{\nano\meter}$~\cite{schwarzCorrugationWeaklyInteracting2017,grewalLocalStiffnessWork2021,schulzElementalIdentificationCombining2018}, depending on the lattice mismatch and the interaction strength. The geometric corrugation also leads to a significant modulation of the local work function $\Delta\Phi_\mathrm{mod}$ within the moiré unit cell, reaching up to $\approx\SI{400}{\milli\electronvolt}$~\cite{grewalLocalStiffnessWork2021,schwarzCorrugationWeaklyInteracting2017,joshiBoronNitrideCu1112012,zhangTuningBandGap2018,farwickzumhagenStructureGrowthHexagonal2016,schulzEpitaxialHexagonalBoron2014}.
 
Steiner et al. demonstrated single crystalline h-BN monolayer growth on Pt(110)~\cite{steinerQuasiliquidLayerPromotes2019}. Upon h-BN growth, the topmost Pt layer reorganizes from the ($1\times2$)-missing row (m.r.) reconstruction of the clean Pt(110) to a (1$\times n$)-m.r. reconstruction with $n=5-6$ (see \textbf{Figure~\ref{fig:structure}}). This rearrangement has been attributed to the high mobility of the Pt atoms under growth conditions and subsequent pinning of the topmost Pt atoms to the \ce{N} sites in h-BN during cooldown. More recently, a non-classical two-step nucleation mechanism was identified, in which a transient, covalently linked h-BN/Pt double layer forms and relaxes into the (1$\times n$)-m.r. arrangement once the nucleus reaches a critical size~\cite{steinerNonclassicalNucleationHexagonal2023}, further underscoring the role of the Pt-\ce{N} bonding.

For h-BN/Pt(110), angle-resolved photoemission spectroscopy (ARPES) measurements show an overall work function reduction of $\SI{0.76}{\electronvolt}$ upon h-BN coverage, mostly attributable to the \enquote{push-back} effect~\cite{auwarterHexagonalBoronNitride2019}, whereas complementary density functional theory (DFT) calculations predict substantial hybridization between \ce{Pt} and h-BN~\cite{thalerSingledomainHBNPt1102020}. More broadly, mixing of metal $\mathrm{d}$-states and the \ce{N} $\mathrm{p_z}$ orbitals is a hallmark of strongly coupled h‑BN/metal interfaces, and is supported by DFT~\cite{schulzEpitaxialHexagonalBoron2014, niuAnalysisMicroscopicMechanism2023} and space-averaging techniques like near edge X-ray absorption fine structure (NEXAFS), photoemission spectroscopy (PES) and phonon dispersion~\cite{preobrajenskiNi3Hybridization2004, preobrajenskiMonolayerHBNChemisorbed2005, rokutaPhononDispersionEpitaxial1997,preobrajenskiMonolayerHBNLatticemismatched2007}. 

However, strongly interacting h-BN/metal systems often exhibit significant corrugation due to the formation of superstructures~\cite{preobrajenskiMonolayerHBNLatticemismatched2007,auwarterHexagonalBoronNitride2019}, where the interaction strength varies considerably across the unit cell. Space-averaging techniques lack the lateral resolution to effectively probe the nuanced differences within the superstructure. In contrast, scanning probe microscopy (SPM) techniques offer the necessary resolution to distinguish and accurately characterize variations of electronic properties and surface dipoles at the atomic-scale. Spectroscopic SPM studies of h‑BN predominantly focused on mapping the local work function~\cite{joshiBoronNitrideCu1112012,chesnyakStripelikeHBNMonolayer2024,joshiControlMolecularOrganization2014,borcaImagePotentialStates2024,grewalLocalStiffnessWork2021,zhangTuningBandGap2018,schulzElementalIdentificationCombining2018,zhangBandgapRenormalizationWork2016,garnicaComparativeStudyInterfaces2016,schulzEpitaxialHexagonalBoron2014}, quantifying the moiré  corrugation~\cite{panUnidirectionalAlignmentOrientation2023,schulzElementalIdentificationCombining2018,schwarzCorrugationWeaklyInteracting2017,grewalLocalStiffnessWork2021}, tracking surface state shifts of the metal substrate~\cite{grewalLocalStiffnessWork2021,zhangTuningBandGap2018,garnicaComparativeStudyInterfaces2016,schulzEpitaxialHexagonalBoron2014}, band gap measurements~\cite{zhangTuningBandGap2018}, and determining mechanical properties~\cite{kochContrastInversionHBN2012,falinMechanicalPropertiesAtomically2017,hinautSuperlubricityBoropheneTribological2025,tranTribologicalCharacteristicsSingleLayer2020,grewalLocalStiffnessWork2021,herdenLateralVerticalStiffness2014}.
However, direct experimental evidence for the local hybridization of metal $\mathrm{d}$ states with $\mathrm{p_z}$ orbitals of the h-BN layer \rev{is still missing}. To date, this interaction has been inferred primarily from spatially averaged spectroscopic measurements and density functional theory (DFT) calculations~\cite{preobrajenskiNi3Hybridization2004,preobrajenskiMonolayerHBNChemisorbed2005,rokutaPhononDispersionEpitaxial1997,preobrajenskiMonolayerHBNLatticemismatched2007,schulzEpitaxialHexagonalBoron2014,niuAnalysisMicroscopicMechanism2023}, whereas its spatial variation at the nanoscale has not yet been experimentally resolved.

Here, we combine SPM and DFT to resolve corrugation, spatial evolution of electronic states, and variations in the work‑function across distinct moiré regions in monolayer h‑BN on Pt(110). We focus on the site-dependent hybridization between Pt and h-BN and its implications for the local electronic properties. This work constitutes the first spatially resolved, site‑selective observation of the \ce{N} $\mathrm{p_z}$-metal $\mathrm{d}$-hybridized state in an h-BN/metal system, providing local validation of theoretical predictions and extending space-averaging NEXAFS/PES results.

\section{Results}

\subsection{Structure and Corrugation}

\begin{figure}
  \includegraphics[width=8.5cm]{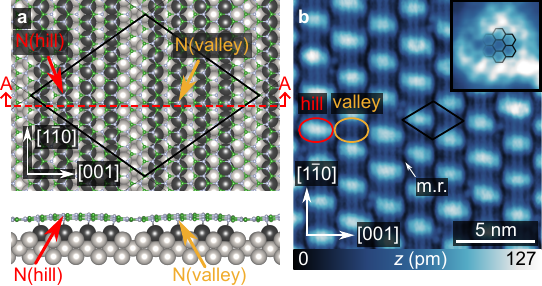}
  \caption{Structure of hexagonal boron nitride (h-BN) on Pt(110). (a)~Top-view (top) and cross section along A-A (bottom) of the density functional theory (DFT)-optimized structure of the h-BN monolayer on Pt(110)~\cite{steinerQuasiliquidLayerPromotes2019}. The h-BN/Pt unit cell is indicated by the black rhombus. Pt-surface atoms are colored in dark grey, Pt-bulk atoms in light grey, B atoms in green and \ce{N} atoms in light blue. The colored arrows mark N atoms at the centers of the hill and valley regions, denoted N(hill) and N(valley), respectively. (b)~Scanning tunneling microscopy (STM) image of h-BN on Pt(110) showing the moiré pattern with characteristic hill and valley regions. The missing-row (m.r.) can be observed as darker vertical lines separating hills from valleys. Sample bias voltage $V=\SI{200}{\milli\volt}$, tunneling current $I=\SI{200}{\pico\ampere}$. Inset: constant height STM image ($2\times\SI{2}{\nano\meter\squared}$) acquired with a \ce{CO}-functionalized tip revealing the hexagonal structure on a hill. The black overlay is to scale and indicates the structure and orientation of h-BN. The feedback was opened at $V=\SI{30}{\milli\volt}$ and $I=\SI{20}{\pico\ampere}$ on a hill region.}
  \label{fig:structure}
\end{figure}

Figure~\ref{fig:structure} shows a structural model and two scanning tunneling microscopy (STM) images of h-BN/Pt(110). The DFT-optimized structure (Figure~\ref{fig:structure}a) reveals that the atoms in the topmost Pt layer are arranged in a (1$\times n$)-m.r. ($n=5-6$) underneath the h-BN layer, where either every fifth or sixth close-packed Pt row at the h-BN/Pt(110) interface is missing~\cite{steinerQuasiliquidLayerPromotes2019}. Furthermore, the lattice incommensurability produces a moiré pattern with regions of high and low apparent STM height, hereafter referred to as \enquote{hill} and \enquote{valley} regions, respectively (see Figure~\ref{fig:structure}b). The bond-resolved STM image acquired with a \ce{CO}-functionalized tip (see inset of Figure~\ref{fig:structure}b) allows for the determination of the h-BN azimuthal orientation with respect to the underlying Pt substrate, where the zigzag direction of the h-BN adlayer aligns with \mbox{[1-10]} of Pt(110). Figure~\ref{fig:structure}a further identifies the N atoms located at the centers of the respective moiré regions, hereafter denoted N(hill) and N(valley). In the valley region, N(valley) occupies an atop site relative to a surface Pt atom, whereas N(hill) in the hill region is positioned above a bridge site. To further clarify the registry, Figure~S1 in the Supporting Information shows a cut along the [1-10] Pt(110) direction of the relaxed structure.

STM contrast reflects a convolution of topography and electronic structure~\cite{chenIntroductionScanningTunneling2021} and is therefore unreliable to precisely determine the corrugation of a two-dimensional (2D) layer, possibly even leading to bias-dependent contrast inversion in STM images~\cite{joshiBoronNitrideCu1112012}. 
To quantify the moiré corrugation, \rev{we turned to non-contact atomic force microscopy (AFM)}. Frequency shift ($\Delta f$), as a function of tip-sample displacement ($z$) spectra~\cite{schulerAdsorptionGeometryDetermination2013, mohnMeasuringShortrangeForce2011,pawlakQuantitativeDeterminationAtomic2020} have been acquired across the distinct moiré regions of h-BN/Pt(110) using a metal-terminated tip (\textbf{Figure~\ref{fig:corrugation}}). The $\Delta f(z)$ spectra in Figure~\ref{fig:corrugation}a exhibit a pronounced dip at a tip-sample displacement of $z\approx\SI{0}{\nano\meter}$. 
The position of such dips can be used as a relative height marker, enabling to determine the corrugation between different moiré regions of the h-BN film. The spectra reveal that the valley regions are closest to the substrate, followed by the m.r., and the hill sites with an overall corrugation of the monolayer of $d_{\mathrm{corr}}= \SI{0.106(0.007)}{\nano\meter}$, given as mean value and standard deviation of repeated measurements (see Experimental Section). This is in excellent agreement with $d_{\mathrm{corr}}=\SI{0.10}{\nano\meter}$ reported by DFT~\cite{steinerQuasiliquidLayerPromotes2019}.
A second minimum is observed at smaller $z$ (see Figure~S2a), however, this regime was not systematically probed to maintain tip stability.

According to previous experimental studies, $d_{\mathrm{corr}}$ depends on the transition metal substrate and varies considerably from the virtually flat h-BN/Ni(111) ($d_{\mathrm{corr}}=\SI{0}{\nano\meter}$)~\cite{muntwilerSurfaceSciencePEARL2017}, the weakly corrugated h-BN/Cu(111) ($d_{\mathrm{corr}}=0.03 - \SI{0.07}{\nano\meter}$)~\cite{schwarzCorrugationWeaklyInteracting2017,grewalLocalStiffnessWork2021} up to the strongly corrugated h-BN/Ir(111) (\rev{$d_{\mathrm{corr}}\approx\SI{0.15}{\nano\meter}$~\cite{farwickzumhagenStructureGrowthHexagonal2016}}). Based on these findings, h-BN on Pt(110) can be classified as a moderately corrugated monolayer. 

\subsection{Interface Resonance and Conduction Band Onset}

To elucidate whether the layer corrugation impacts the local electronic structure, we performed site-specific scanning tunneling spectroscopy (STS) on hills and valleys, as well as on clean Pt(110) (\textbf{Figure~\ref{fig:sts}}). The spectra are presented as normalized differential conductance spectra ($(\mathrm{d}I/\mathrm{d}V)/(I/V)$), \rev{where}  the measured differential conductance ($\mathrm{d}I/\mathrm{d}V$) signal is divided by $(I/V)$ to reduce the exponential tunneling background, thereby improving the identification of spectral features~\cite{feenstraTunnelingSpectroscopySi11121987, cochranePronouncedPolarizationinducedEnergy2015a}.

On clean Pt (black spectrum), a pronounced state at a sample bias voltage $V\approx\SI{-1.1}{\volt}$ is observed. Its intensity is periodically modulated along the [001] direction of Pt(110) with a period equal to the inter-row spacing of the close-packed Pt-rows, i.e. $\SI{0.78}{\nano\meter}$ (Figure~S3), while no modulation is observed along rows. This anisotropy indicates a state confined perpendicular to the rows but extended along them, i.e. a quasi-one-dimensional electronic state.
In literature, ARPES on clean Pt(110)(1$\times$2)-m.r.~\cite{amannElectronicallyDrivenPhase2010} reports a state at an energy of $E\approx\SI{-1}{\electronvolt}$ at $\overline{\Gamma}$. Upon \ce{Br} adsorption, the surface reconstructs to c(2$\times$2)-Br/Pt(110) or (3$\times$1)-Br/Pt(110), depending on coverage, and the state at $E\approx\SI{-1}{\electronvolt}$ state is quenched. Its pronounced sensitivity to surface reconstruction indicates a surface origin, consistent with a surface resonance or surface state rather than a bulk state. Supporting this interpretation, DFT calculations for an unreconstructed Pt(110) surface~\cite{herrera-suarezElectronicBandStructure2012} show surface resonances at $\overline{\Gamma}$ between $\SI{0}{\electronvolt}$ and $\SI{-1.2}{\electronvolt}$, composed of $d_{z^{2}}$ and $\mathrm{d}_{yz}$ wave functions. Their symmetry permits overlap along the close-packed rows but suppresses it across the missing rows, resulting in confinement along [001]. We thus assign the $(\mathrm{d}I/\mathrm{d}V)/(I/V)$ feature on clean Pt(110) to a quasi-one-dimensional surface resonance.

Compared with clean Pt(110), h-BN induces a site-dependent shift of the surface resonance (Figure~\ref{fig:sts}a). As it resides at the h‑BN/Pt interface, we refer to it as an interface resonance hereafter.
Its energy is shifted upwards to $V\approx\SI{-650}{\milli\volt}$ on the valleys (orange spectrum) and down to $V\approx\SI{-1500}{\milli\volt}$ on the hills (red spectrum), with significantly lower intensity on the hills. The latter result contrasts with prior reports, where h-BN overlayers generally shift surface states/resonances of the respective substrate upwards in energy or suppress them entirely~\cite{auwarterHexagonalBoronNitride2019}.

The observed shifts can be tentatively explained by the one-dimensional barrier model of Armbrust et al.~\cite{armbrustModelPotentialDescription2017}, which correlates the interface resonance energy with the adsorbate-metal distance for graphene on Ag(111). The model neglects lateral variations in electronic states and is strictly valid only for two-dimensional interface resonances confined along the surface normal. Conceptually, the interface resonance energy depends on both the surface potential barrier height and its position relative to the surface. Consequently, two adsorbate‑induced effects compete: lowering of the metal–adsorbate barrier (downshift in interface resonance energy) and migration of the adsorbate–vacuum barrier toward the metal (upshift in interface resonance energy), producing non‑monotonic shifts with adsorbate–metal distance. The model predicts an upshift for small adsorbate-metal distances (here: valley), and a downshift for larger separations (hill), in agreement with our STS spectra in Figure~\ref{fig:sts}. 

Recall that, during growth, h‑BN induces a (1$\times n$)-m.r. reconstruction of Pt(110). This rearrangement likely enhances orbital overlap along [001] (see Figure~\ref{fig:structure}), weakening the confinement of the interface resonance perpendicular to the \ce{Pt} rows and yielding a more two‑dimensional, laterally delocalized interface resonance. In this regime, the model of Armbrust et al.~\cite{armbrustModelPotentialDescription2017} is an appropriate description. As a consequence of the different adlayer potentials of graphene and h-BN, quantitative agreement between the model and the experimental shifts for h-BN is not expected. Nonetheless, the general trend of the energy shift is well captured. Moreover, the observed reduction in interface resonance intensity on the hills is consistent with the model, which predicts a lower interface resonance probability density in front of the adsorbate layer as the adsorbate-metal separation increases. Consistently, DFT for h‑BN/Ag(111) predicts a surface state upshift at short separations and a downshift at larger separations~\cite{garnicaComparativeStudyInterfaces2016}, although experimentally only the upshift is observed. Note that the Ag(111) feature is a true surface state located in a projected bulk band gap, unlike the Pt(110) resonance, and we therefore refer to it as such.

The spectra in Figure~\ref{fig:sts}a and b also reveal that the conduction band onset, defined by the sharp increase in $(\mathrm{d}I/\mathrm{d}V)/(I/V)$ slope, is lower by $\approx\SI{300}{\milli\volt}$ on the valleys compared to the hills. We attribute this shift to a reduced local work function in the valleys, which causes a corresponding downshift in the conduction band onset~\cite{koitzStructuralElectronicProperties2013,schulzEpitaxialHexagonalBoron2014}. The work function reduction is discussed in detail in the Work Function Modulation section (see below). In contrast, the valence band onset is less clearly defined and exhibits a more complex structure, being shifted towards more positive energies on the valleys compared to the hills (see Figure~\ref{fig:sts}b). Furthermore, on the hills, an additional state enhances the conductance around $V\approx\SI{-3000}{\milli\volt}$. The distinctly different behaviors of the conduction band onset and valence band onset can be attributed to their differing elemental contributions: the conduction band is primarily composed of \ce{B}-related states, whereas the valence band predominantly consists of \ce{N}-related states~\cite{topsakalFirstprinciplesStudyTwo2009}. As will be discussed in the following, the \ce{N} atoms interact more strongly with the substrate. Consequently, \ce{N}-related states experience a more pronounced perturbation, leading to the observed complex electronic structure. A similar phenomenon was reported for \ce{MoS2} on Au(111), where the conduction and valence bands display different behaviors due to the differing orbital characters of the involved states~\cite{silvaSpatialVariationGeometry2022}.

\subsection{Hybridization of h-BN and Pt(110)}
 
The $\mathrm{d}I/\mathrm{d}V$ spectra shown in \textbf{Figure~\ref{fig:fermi}}a were acquired in a narrower $V$ range compared to the spectra in Figure~\ref{fig:sts}, which allows to better resolve states close to $E_\mathrm{F}$. 
The main peak, indicated by an arrow, appears slightly above $E_\mathrm{F}$ for the valleys at $V\approx\SI{110}{\milli\volt}$, and slightly below $E_\mathrm{F}$ for the hills at $V\approx\SI{-70}{\milli\volt}$.
The calculated local density of states (LDOS) projected onto N(valley) and N(hill) (see Figure~\ref{fig:structure}a) is shown in Figure~\ref{fig:fermi}b and agrees well with experiment, with LDOS peaks at $E\approx\SI{100}{\milli\electronvolt}$  (valley) and $E\approx\SI{-150}{\milli\electronvolt}$ (hill). On the valleys an additional pronounced peak at $E\approx\SI{400}{\milli\electronvolt}$ can be seen. A feature at similar energies is also present in the differential conductance spectra, while having a lower intensity. According to DFT, this peak originates from an antibonding Pt $\mathrm{d}$-\ce{N} $\mathrm{p_z}$ hybrid state, hereafter referred to as antibonding hybrid state. The corresponding bonding counterpart shifts to lower energy, at $\approx\SI{-9}{\electronvolt}$, and is thus not experimentally accessible by STS. At the hills, where the distance between h-BN and Pt is comparably large ($\SI{0.33}{\nano\meter}$), the majority of the antibonding hybrid state is located below $E_\mathrm{F}$. At the valleys, where the h-BN layer sits $\SI{0.106(0.007)}{\nano\meter}$ closer to the metal substrate, a stronger overlap between the wave functions pushes the antibonding hybrid state above $E_\mathrm{F}$. A Bader analysis \cite{tangCodeBaderCharge2023, tangGridbasedBaderAnalysis2009} shows a moderate partial charge transfer of $\approx$ 0.1~e from the \ce{N} towards the Pt, indicating a local bonding contribution. Based on the experimental and theoretical results, the simplified bonding schematic in Figure~\ref{fig:fermi}c illustrates our proposed hybridization mechanism. The \ce{B} atoms do not show any signs of hybridization~\cite{thalerSingledomainHBNPt1102020}.

A comparison between the interface resonance near $V\approx\SI{-1000}{\milli\volt}$ and antibonding hybrid state reveals a notably different behavior. The interface resonance shifts either upward or downward in energy depending on the moiré region, while the antibonding hybrid state consistently exhibits an upshift in both valleys and hills. This discrepancy can be explained by the fundamentally different nature of the two states following h-BN adsorption. The interface resonance can be considered a spatially extended state, with its LDOS distributed across the entire surface. The energy shifts of such delocalized states can be readily explained with the Armbrust model~\cite{armbrustModelPotentialDescription2017}. In contrast, the antibonding hybrid state is strongly localized to the \ce{N} atoms~\cite{thalerSingledomainHBNPt1102020}, and therefore needs to be treated more in terms of hybridization of localized states, as described by the simplified bonding mechanism in Figure~\ref{fig:fermi}c.

\subsection{Work Function Modulation}

Finally, we examined how corrugation and hybridization modulate the local \rev{sample} work function \rev{($\Phi_\mathrm{s}$)}, combining field‑emission resonance spectroscopy (FERS), the shifts of the conduction band onset and electrostatic potential calculations. For bias voltages exceeding the sample work function ($V>\Phi_\mathrm{s}$), \rev{$\mathrm{d}I/\mathrm{d}V$} shows field-emission (Gundlach) resonances due to resonant standing waves in the tip-induced triangular potential well normal to the surface~\cite{gundlachZurBerechnungTunnelstroms1966,binnigTunnelingSpectroscopyInverse1985,beckerElectronInterferometryCrystal1985,coombsFineStructureField1988}. Their energies \rev{$E_n$ are given by}:
\begin{equation}
    E_n = \mathrm{e} V_n=\Phi_\mathrm{s}+ \left(\frac{3\pi \hbar \mathrm{e}}{2 \sqrt{2 m}}\right)^{2/3} F^{2/3} \left(n-\frac{1}{4}\right)^{2/3} \quad \text{for } n=1,2,3,\dots
    \label{eq:FERS}
\end{equation}

where $F$ is the applied electric field and $V_n$ is the bias voltage where the $n^\mathrm{th}$ resonance occurs. Thus, a linear fit of $V_n$ versus $\left(n-\frac{1}{4}\right)^{2/3}$ yields $\Phi_\mathrm{s}$ as the intercept, enabling to map the local work-function~\cite{kubbyParticleVariablesizeBox1993,kumagaiLocalElectronicStructure2016,bonoCONDUCTANCEOSCILLATIONSSCANNING,borcaImagePotentialStates2024}.

\textbf{Figure~\ref{fig:fers}}a shows field emission resonance (FER) line spectra of h-BN/Pt(110) acquired along the [001] direction of Pt(110). The two spectra extracted on the hill and valley in Figure~\ref{fig:fers}b exhibit four distinct peaks. The peak of 0\textsuperscript{th} order lies close to the space-averaged work function $\Phi_\mathrm{avg}$ of h-BN/Pt(110) as determined by PES~\cite{thalerSingledomainHBNPt1102020}, but because its position is strongly influenced by the image potential~\cite{linManifestationWorkFunction2007,kolesnychenkoFieldemissionResonanceMeasurements2000}, it is not considered for quantitative analysis. Including peaks $n=1-3$ in Equation~\ref{eq:FERS} yields an average work function of $\Phi_\mathrm{avg}=\SI{4689(11)}{\milli\electronvolt}$ for h-BN/Pt(110). This value is in excellent agreement with $\Phi_\mathrm{avg}=\SI{4720}{\milli\electronvolt}$ for h-BN/Pt(110) obtained by PES~\cite{thalerSingledomainHBNPt1102020}. For the valleys, a local work function value $\Phi_\mathrm{valley}=\SI{4617(20)}{\milli\electronvolt}$ is obtained, while for the hills $\Phi_\mathrm{hill}=\SI{4727(14)}{\milli\electronvolt}$ is determined, resulting in a modulation of the local work function of $\Delta\Phi_{\mathrm{mod}}=\SI{110(25)}{\milli\electronvolt}$ within the unit cell. These values were obtained by averaging the work function values of the line spectra in Figure~\ref{fig:fers}c over the respective moiré regions and were reproduced with independent tip configurations (see Experimental Section).

In addition, FER spectra were acquired at the boundary between an h-BN island and Pt(110) (Figure~S5). Compared to clean Pt(110), the work function is reduced by $\Delta\Phi_\mathrm{avg}\approx\SI{1300}{\milli\electronvolt}$ on h-BN/Pt(110). This estimate is based on the position of the first FER peak ($n=1$)\cite{schulzEpitaxialHexagonalBoron2014}, as higher order peaks were not observed on clean Pt within the given bias range. This value contrasts the $\Delta\Phi_\mathrm{avg}=\SI{760}{\milli\electronvolt}$ obtained via PES~\cite{thalerSingledomainHBNPt1102020}, highlighting the significant influence of the image potential on the position of the first FER peak. Therefore, the apparent work function reduction of $\Delta\Phi\approx\SI{1300}{\milli\electronvolt}$ should be regarded as qualitative rather than quantitative. 

For h-BN/Pt(110), the observed modulation in the local work function, $\Delta\Phi_{\mathrm{mod}}=\SI{110(25)}{\milli\electronvolt}$, lies at the lower end of the reported values compared to other metals. This is somewhat surprising given (i) the considerable monolayer corrugation of $d_{\mathrm{corr}}\approx\SI{0.11}{\nano\meter}$ and (ii) the DFT-predicted charge transfer from \ce{N} to \ce{Pt} at the valley regions, which should further enhance the local work function contrast. For context, the weakly corrugated monolayer on Cu(111) ($d_{\mathrm{corr}}=\SI{0.06}{\nano\meter}$) shows local work function modulations between $\Delta\Phi_{\mathrm{mod}}\approx\SI{50}{\milli\electronvolt}$~\cite{grewalLocalStiffnessWork2021} and $\Delta\Phi_{\mathrm{mod}}\approx\SI{300}{\milli\electronvolt}$~\cite{grewalLocalStiffnessWork2021,schwarzCorrugationWeaklyInteracting2017,joshiBoronNitrideCu1112012}, depending on the moiré wavelength~\cite{zhangTuningBandGap2018}. For the strongly corrugated h-BN/Ir(111)($d_{\mathrm{corr}}=\SI{0.15}{\nano\meter}$~\cite{farwickzumhagenStructureGrowthHexagonal2016}) a modulation of $\Delta\Phi_{\mathrm{mod}}\approx\SI{400}{\milli\electronvolt}$ has been observed~\cite{schulzEpitaxialHexagonalBoron2014}.

\begin{figure}
  \includegraphics[width=8.5cm]{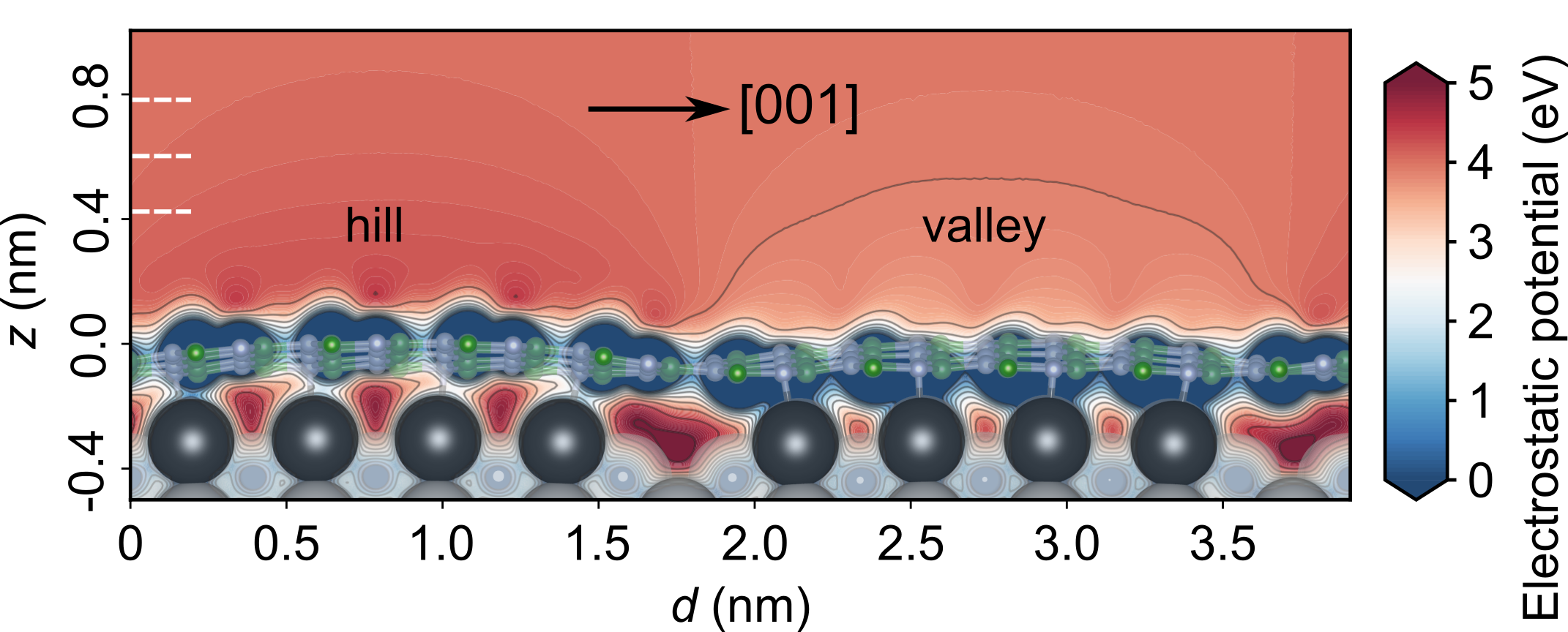}
  \caption{Vertical cross section of the calculated electrostatic potential across the hBN/Pt(110) interface along the [001] direction of Pt. For clarity a ball and stick model is overlaid. At the same $z$ distance, the hill region exhibits a higher electrostatic potential compared to valley region, indicating a higher local work function of the former. $z=0$ is set at the highest N atom of the hill site. The white dashed lines on the top left side indicate the heights where the electrostatic potential $xy$ maps im Figure~S5 have been extracted.}
  \label{fig:elecpot}
\end{figure}

The low apparent work function modulation obtained on h-BN/Pt(110) by FERS can be \rev{attributed to} the distance dependence of the electrostatic potential. The work function is defined as the energy barrier an electron at $E_\mathrm{F}$ has to overcome on its way out into the vacuum. This barrier depends on the local surface dipole and is lower in the valley regions, where the h-BN lies closer to the Pt. There, both an enhanced push-back effect and N$\rightarrow$Pt charge transfer, driven by stronger N p\textsubscript{z}–Pt d hybridization, reduce the surface dipole. The resulting electrostatic potential differences between hill and valley cause local electric fields parallel to the surface which smooth out these differences with increasing distance from the surface. As a result, at large distances the electrostatic potential above all regions of the surface converges to a common value $E_\mathrm{vac}$. Following the approach by Schulz et al.~\cite{schulzEpitaxialHexagonalBoron2014} we calculated the electrostatic potential at the h-BN/Pt(110) interface. \textbf{Figure~\ref{fig:elecpot}} shows a vertical cut along the (001) direction of Pt(110) with the origin of $z$ set at the highest N atom of the h-BN hill site. It clearly exhibits the higher electrostatic barrier at the hill sites and \rev{a reduced} barrier over the valley sites. Furthermore, it illustrates the decay of the lateral variation of the electrostatic potential as a common electrostatic level $E_\mathrm{vac}$ is approached at large distances. The electric field between patches of different work function manifests itself in Figure~\ref{fig:elecpot} as electrostatic potential gradients parallel to the surface.

Field-emission resonances are measured at rather large tip-sample distances~\cite{aladyshkinFieldEmissionResonancesThin2022} (compared to typical distances used in tunneling conditions), where the lateral contrast of the electrostatic potential is already reduced. As discussed in the Supporting Information, the length scale over which the FER spectra average, resulting from the electrostatic smoothing in combination with the finite size of the tip apex, is in the order of a few nanometers, and therefore comparable to the size of the moiré unit cell ($\approx\SI{2.8}{\nano\meter}$ along [1-10] and $\approx\SI{3.9}{\nano\meter}$ along [001]), so that the spectra average over regions of different $\Phi_\mathrm{s}$~\cite{zhangTuningBandGap2018}. Therefore, the observed $\Delta \Phi_\mathrm{mod} = \SI{110(25)}{\milli\electronvolt}$ determined by FERS underestimates the actual local sample work function modulation and should be regarded as a lower bound.

\rev{In contrast, the conduction band onset is measured in the tunneling regime and therefore probes the electrostatic potential variations much closer to the surface.} Its lateral modulation is therefore a much closer approximation to the true work function variation. From the $\mathrm{d}I/\mathrm{d}V$ data in Figure~\ref{fig:sts} one infers a \rev{work function} corrugation $\Delta \Phi_\mathrm{mod}$ of $\approx\SI{300}{\milli\electronvolt}$. The smoothing of the electrostatic potential differences with increasing distance from the surface is further illustrated by the calculated maps of the electrostatic potential at distinct heights shown in Figure~S6 in the Supporting Information. At $z = \SI{0.42}{\nano\meter}$, the calculated hill-valley potential difference amounts to $\SI{315}{\milli\electronvolt}$, decreasing to $\SI{127}{\milli\electronvolt}$ at $z = \SI{0.78}{\nano\meter}$. The calculations thus reproduce qualitatively both the modulation of $\SI{300}{\milli\electronvolt}$ obtained at small tip-sample distances (conduction band onset shifts) as well as the value of $\SI{110(25)}{\milli\electronvolt}$ determined at larger tip-sample distances (FERS).

\rev{Our results highlight that comparing work function modulation values for different h-BN/metal interfaces requires consideration of the measurement conditions. The apparent magnitude} of the modulation depends on the one hand on the height above the surface at which it is probed by different methods, e.g. FERS or conduction band offset. On the other hand it depends on the lateral averaging, which is determined by the moiré periodicity and also by the size of the probe.

\section{Conclusion}

\rev{By combining high-resolution SPM methods and DFT calculations, we investigated} the interplay between the geometry and the electronic surface and interface \rev{resonances}. The delocalized interface resonance responds to the modification of the surface potential barrier in \rev{two ways. As the h-BN-Pt distance decreases, the metal-h-BN barrier is reduced, shifting the interface resonance downwards in energy. At the same time, the h-BN-vacuum barrier is also displaced towards the surface, which causes an upward shift.} The former effect dominates on the hills (downshift), the latter on the valleys (upshift). Next, we considered the N p\textsubscript{z}-Pt d antibonding hybrid state. At small h-BN-substrate separations, i.e. in the valleys, the larger overlap causes a larger bonding-antibonding splitting which pushes the antibonding state above $E_\mathrm{F}$, thereby inducing a N$\rightarrow$Pt charge transfer. Both, the push-back effect and the charge transfer reduce the electrostatic potential above the valleys, as compared to the hill sites, thus causing the observed lateral variation of the \rev{local} work function. The conduction band, being composed mainly from B states, is most strongly dependent on the electrostatic potential and therefore its onset traces closely the local work function variations.

\rev{A key observation is the} locally varying occupation of the antibonding hybrid state. Depending on the matching of N and Pt sites it is shifted through $E_\mathrm{F}$ as is revealed by the $\mathrm{d}I/\mathrm{d}V$ data and confirmed by the DFT calculations. \rev{At the valley sites, where the antibonding state it shifted above $E_\mathrm{F}$, the strength of the bonding interaction is increased, which in turn reduces the h-BN-Pt distance.} As a result, not only the geometric corrugation, but in further consequence the position of the surface and interface \rev{resonances}, the work function and the charge \rev{transfer between h-BN and Pt} is ultimately governed by the presence or absence of the N-Pt coincidence.
\rev{The moiré-induced local variations in hybridization, charge density and work function identify hill and valley regions as electronically distinct adsorption environments. Future studies will clarify whether these local differences lead to site-selective adsorption of small molecules and metal clusters and affect their energy level alignment or reaction barriers, potentially extending the role of h-BN beyond that of a decoupling layer.}

\section{Experimental Section}
\threesubsection{Experimental Details}\\

STM and AFM experiments have been conducted using a commercial low-temperature scanning probe microscope (Infinity SPM, Scienta Omicron GmbH) in ultrahigh vacuum ($p\approx\SI{1e-10}{\milli\bar}$) and at a temperature of $\approx\SI{8.5}{\kelvin}$. Bias voltage ($V$) is given as sample bias with respect to the tip, such that occupied and unoccupied sample states are probed at negative and positive bias voltages, respectively. The experiments were performed using a qPlus sensor~\cite{giessiblQPlusSensorPowerful2019} (resonance frequency $f_0 \approx \SI{24}{k\hertz}$, quality factor $Q\approx \num{200000}$, spring constant $k =\SI{1800}{\newton\per\meter}$). For tip functionalization a small amount of \ce{CO} was dosed directly onto the cold sample in the microscope ($T_{\mathrm{max}}<\SI{10}{\kelvin}$). The AFM was operated in the frequency modulation mode. d$I$/d$V$ spectroscopy has been performed using lock-in detection of the tunneling current $I$ by adding a sinusoidal voltage modulation ($V_\mathrm{mod}$) at $\SI{759}{\hertz}$ to the sample bias voltage. 

STM and AFM images have been processed with Gwyddion~\cite{necasGwyddionOpensourceSoftware2012}. A 2D Fast Fourier Transform (FFT) filter was used to remove high-frequency noise components.

Pt(110) (MaTeck) was cleaned by consecutive cycles of \ce{Ne+} sputtering ($\SI{2}{\kilo\electronvolt}$) and annealing to a temperature $T_{\mathrm{sample}} = \SI{920}{\degreeCelsius}$ prior to h-BN growth. h-BN was grown via chemical vapor deposition of borazine (purchased from Katchem) following a modified growth protocol from Steiner et al.~\cite{steinerQuasiliquidLayerPromotes2019}: borazine was dosed via a capillary onto the hot Pt(110) surface held at $T_{\mathrm{sample}}=\SI{920}{\degreeCelsius}$ for $\SI{30}{\second}$. The opening of the capillary was kept at a distance of about $\SI{1}{\centi\meter}$ form the Pt surface, which resulted in the large scale growth of h-BN. After dosing, the Pt was kept at $T_{\mathrm{sample}}=\SI{920}{\degreeCelsius}$ for another $\SI{15}{\second}$ to ensure complete conversion of borazine to h-BN. As an optional last step, the sample was kept at $T_{\mathrm{sample}}=\SI{920}{\degreeCelsius}$ for $\SI{15}{\min}$ to desorb some of the h-BN, which allows easier tip preparation and enables probing also the Pt(110) surface by SPM.

\threesubsection{Reproducibility and Uncertainty Analysis}\\

\begin{figure}
  \includegraphics{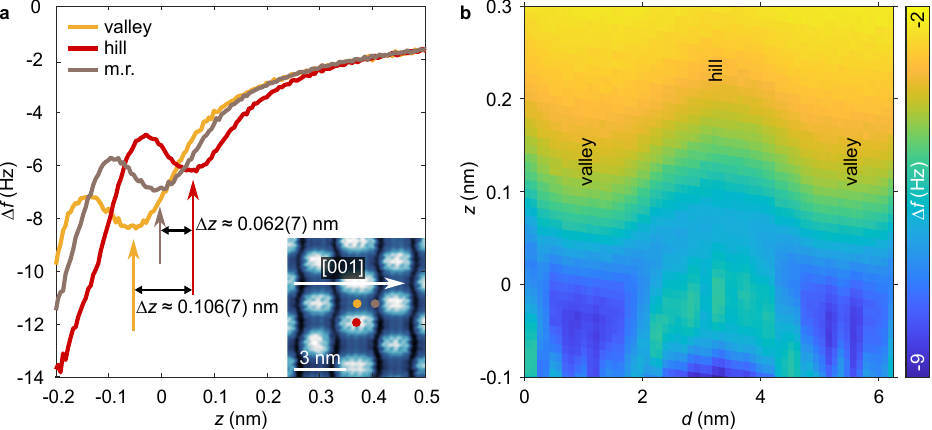}
  \caption{(a)~Frequency shift as a function of tip-sample displacement ($\Delta f(z)$) spectra measured on distinct locations on the h-BN monolayer, as indicated by the colored dots in the STM inset (bottom right corner, $V=\SI{-50}{\milli\volt}$ and $I=\SI{50}{\pico\ampere}$). For the hill, valley and m.r., the minima of the dips in the $\Delta f(z)$ curves are marked by arrows, revealing a corrugation of $d_{\mathrm{corr}}\approx\SI{0.11}{\nano\meter}$ within the h-BN monolayer. (b)~$\Delta f(z)$ spectra acquired along the white arrow shown in the inset in (a). The feedback was opened at a set point of $V = \SI{-50}{\milli\volt}$ and $I = \SI{50}{\pico\ampere}$ on a hill region, corresponding to $z=0$. (a,~b)~Positive $z$ corresponds to a distance increase with respect to the STM set point. $V=\SI{4}{\milli\volt}$ and $A=\SI{40}{\pico\meter}$ for all spectra.}
  \label{fig:corrugation}
\end{figure}

\begin{figure}
  \includegraphics{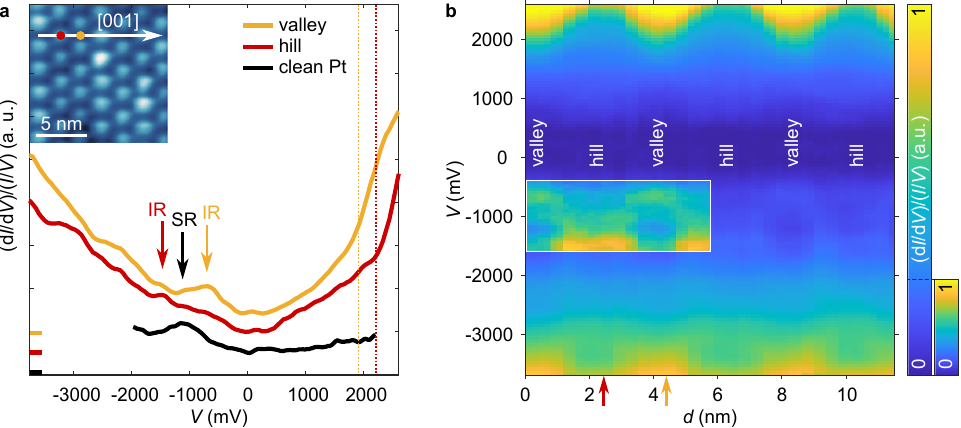}
  \caption{(a)~Normalized differential conductance spectra $(\mathrm{d}I/\mathrm{d}V)/(I/V)$ acquired on a hill, a valley and clean Pt(110)-(1$\times$2)-m.r., as indicated by the colored dots in the STM inset in the top left corner. A black arrow marks the surface resonance (SR) of the clean Pt, while orange and red arrows indicate the corresponding interface resonance (IR) at the hill and valley site of the h-BN covered surface, respectively. The spectra are vertically offset for clarity, and the zero-conductance level for each spectrum is indicated by a marker on the y-axis in the respective color. The conduction band onset of h-BN is marked with the dashed line in the respective color. Tunneling parameters for the STM inset are $V=\SI{-1500}{\milli\volt}$ and $I=\SI{30}{\pico\ampere}$. (b)~$(\mathrm{d}I/\mathrm{d}V)/(I/V)$ spectra acquired along the white arrow shown in the inset in (a). The red and orange arrows indicate where the spectra shown in (a) were extracted. The white rectangle shows a contrast-enhanced overlay of the same data set, replotted with an adjusted color scale to highlight the modulation of the interface resonance. The original $d$ and $V$ coordinates are preserved and the corresponding color scale is shown at the bottom right. The dataset without overlay is shown in Figure~S4 in the Supporting Information.$(\mathrm{d}I/\mathrm{d}V)/(I/V)$ set point: $V=\SI{-3800}{\milli\volt}$, $I=\SI{700}{\pico\ampere}$ and sample bias modulation $V_{\mathrm{mod}}=\SI{30}{\milli\volt_{rms}}$ for all spectra.}
  \label{fig:sts}
\end{figure}

\begin{figure}
  \includegraphics{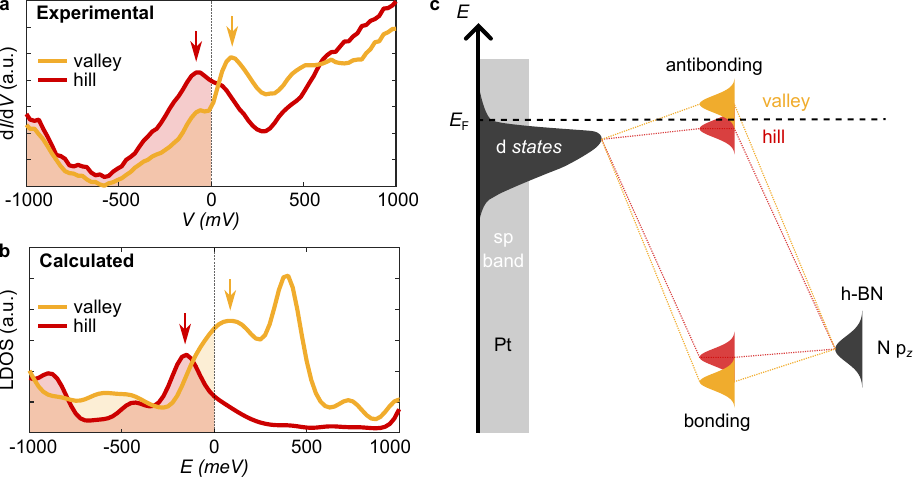}
  \caption{Local bond formation of h-BN on Pt(110). (a) Differential conductance ($\mathrm{d}I/\mathrm{d}V$) spectra acquired at the hill and valley. The peaks associated with the antibonding hybrid state are indicated by arrows and their occupation is indicated by the shaded area in the corresponding colors. The majority of the antibonding hybrid state is located below (above) $E_\mathrm{F}$ at the hill (valley). $(\mathrm{d}I/\mathrm{d}V)$ set point: $V=\SI{1500}{\milli\volt}$, $I=\SI{500}{\pico\ampere}$; $V_{\mathrm{mod}}=\SI{30}{\milli\volt_{rms}}$. (b) DFT calculated local density of states (LDOS) projected onto \ce{N} atoms in proximity to \ce{Pt} (N(valley)) and onto \ce{N} at larger \ce{N}-Pt distance (N(hill)). (c) Proposed bonding scheme of h-BN on Pt(110) based on the experimental and theoretical data in (a) and (b). The antibonding hybrid state is shifted above $E_\mathrm{F}$ at the valley site, resulting in the formation of a bond between h-BN and Pt. The corresponding bonding hybrid state lies at $E\approx\SI{-9}{\electronvolt}$ as revealed by angle-resolved photoemission spectroscopy (ARPES)~\cite{thalerSingledomainHBNPt1102020}.}
  \label{fig:fermi}
\end{figure}

\begin{figure}
  \includegraphics{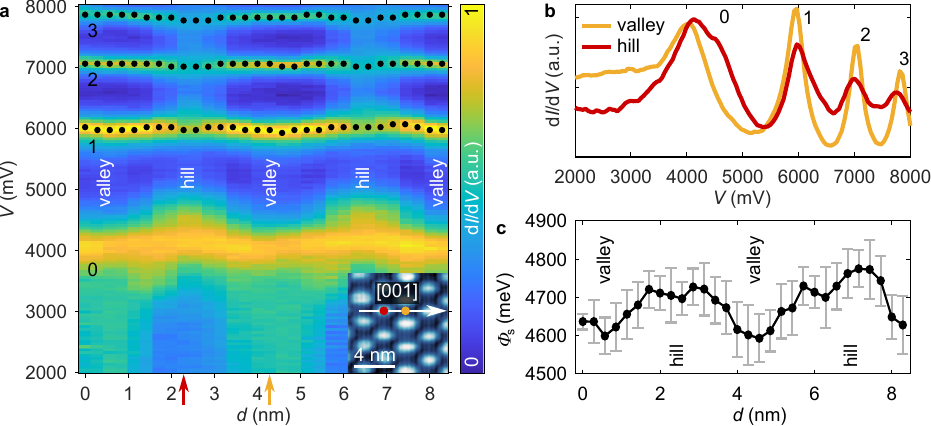}
  \caption{Field emission resonance spectroscopy (FERS) of h-BN/Pt(110). (a) FERS line spectra acquired along the [001] direction of Pt, as indicated by white arrow shown in the inset in the bottom right corner. The locations of FERS peaks of 1\textsuperscript{st}, 2\textsuperscript{nd} and 3\textsuperscript{rd} order are marked with black dots. The colored arrows mark the locations of the spectra shown in (b). (b) FERS spectra acquired at a valley and a hill as indicated by the colored dots in the STM image inset in (a). Tunneling parameters for the STM image are $V=\SI{500}{\milli\volt}$ and $I=\SI{200}{\pico\ampere}$. (c) Fitted sample work function $\Phi_\mathrm{s}$ (filled dots) along the white arrow shown in the inset in (a). The gray error bars correspond to the standard deviation of the intercept according to Eq.\ref{eq:FERS}. The feedback was opened at $V=\SI{2000}{\milli\volt}$, $I=\SI{200}{\pico\ampere}$. $V_{\mathrm{mod}}=\SI{15}{\milli\volt_{rms}}$.}
  \label{fig:fers}
\end{figure}

The h-BN monolayer was grown on two different Pt(110) single crystals in about 10 independent preparations. As h-BN grows with exceptional quality on Pt(110)~\cite{steinerQuasiliquidLayerPromotes2019}, essentially free of defects and grain boundaries, no significant differences between the two crystals or between individual preparations were observed. All spectra shown in Figures~\ref{fig:corrugation}--\ref{fig:fers} are representative of data sets acquired with several distinct tip configurations and on various sample regions.

Corrugation: The corrugation values reported in Figure~\ref{fig:corrugation} represent mean values and standard deviations obtained from repeated $\Delta f(z)$ measurements with distinct tip terminations and on different sample areas.

Conduction band onset, surface resonance/interface resonance energies, and antibonding hybrid state: Owing to the non-negligible hybridization with the substrate, the spectral features in the $(\mathrm{d}I/\mathrm{d}V)/(I/V)$ spectra in Figure~\ref{fig:sts} and Figure ~\ref{fig:fermi} are broadened, so that neither the interface resonance, surface resonance and antibonding hybrid state peak maxima nor the conduction band onset are sharply defined. The corresponding energies are therefore given as estimates without explicit uncertainties. However, all reported features were reproducible and consistent across different tip configurations and sample preparations.

FERS: For the FERS data, the error bars in Figure~\ref{fig:fers}c correspond to the standard deviation of the intercept obtained from the linear fit according to Equation~\ref{eq:FERS} for each individual point spectrum. The average work function $\Phi_\mathrm{avg}$ as well as the local values $\Phi_\mathrm{hill}$ and $\Phi_\mathrm{valley}$ quoted in the text were obtained by averaging the work function values of the line spectra shown in Figure~\ref{fig:fers}c, either over the whole moiré unit cell or over those assigned to the respective hill and valley regions. The stated uncertainties are the corresponding standard deviations. FER spectra acquired on different sample areas with other tip configurations yielded work function modulations that agree with these values within the reported uncertainties.

\threesubsection{Computational Methods}\\

The DFT calculations were performed using the Vienna Ab-initio Simulations Package (VASP)~\cite{kresseInitioMolecularDynamics1993, kresseEfficiencyAbinitioTotal1996} with the Perdew-Burke-Ernzerhof (PBE) xc functional~\cite{perdewGeneralizedGradientApproximation1996} and DFT-D3 corrections~\cite{grimmeConsistentAccurateInitio2010} to include dispersion interactions. The settings for the structural optimization are described in Ref.~\cite{steinerQuasiliquidLayerPromotes2019}: Brillouin-zone integration was carried out on a $2 \times 2 \times 1$ $k$-point mesh, and a cutoff energy of 400 eV. The substrate was represented by a six-layer Pt(110) slab with an optimized DFT-D3 lattice constant of $\SI{3.92}{\angstrom}$. The slabs, including the BN layer, were separated by approximately 19~\AA \ of vacuum. For the h-BN layer a $(10 \times10)$ superstructure was assumed. Relaxation of the BN adlayer and the four uppermost substrate layers was performed until the residual forces were smaller than $\SI{0.01}{\electronvolt\per\angstrom}$.
The Bader analysis was performed with the Bader code from the Henkelman group \cite{tangCodeBaderCharge2023, tangGridbasedBaderAnalysis2009}. To obtain a smooth electrostatic potential, the local potential excluding the semilocal exchange-correlation contributions (flag LVHAR=True) was evaluated for the same structure using a significantly increased cut-off energy of 1000 eV, at least 25~Å vacuum, dipol corrections in the direction perpendicular to the surface (flag LDIPOL=T) and only a single k-point. In line with the experimental sign convention, calculated energies are given with respect to $E_\mathrm{F}$, so that occupied (unoccupied) states appear at negative (positive) energies.

\medskip
\textbf{Acknowledgements} \par 
M.T. and L.L.P. acknowledge support from the ERC under the European Union's Horizon 2020 research and innovation programme (grant agreement no. 101039746) funded by the European Union. The computational results have been achieved using the Austrian Scientific Computing (ASC) infrastructure.

\medskip

%
\bibliographystyle{MSP}
\bibliography{hbn}


\end{document}